\documentclass{article}

\usepackage{microtype}
\usepackage{graphicx}
\usepackage{subfigure}
\usepackage{booktabs} %

\usepackage{hyperref}

\usepackage[accepted]{preprint}

\newif\ifdraft
\draftfalse
\usepackage{xcolor}

\newcommand{\stnew}[1]{\ifdraft{\color{blue}#1}\else#1\fi}

\newcommand{\amdnew}[1]{#1}

\newcommand{\infmem}{Infmem\xspace}
\newcommand{\kvcache}{KV cache\xspace}

\colorlet{editcolor}{black}
\newcommand{\extremelatencylightindividual}{\textcolor{editcolor}{1.13$\times$}\xspace}
\newcommand{\extremelatencyheavy}{\textcolor{editcolor}{1.14$\times$}\xspace}
\newcommand{\extremelatencylight}{\textcolor{editcolor}{1.38$\times$}\xspace}
\newcommand{\extremelongstepmean}{\textcolor{editcolor}{3.89$\times$}\xspace}
\newcommand{\extremelongstepmax}{\textcolor{editcolor}{1.40$\times$}\xspace}
\newcommand{\extremeshortstepmean}{\textcolor{editcolor}{6.14$\times$}\xspace}
\newcommand{\moderatesyntheticmin}{\textcolor{editcolor}{1.01$\times$}\xspace}
\newcommand{\moderatesyntheticmax}{\textcolor{editcolor}{1.14$\times$}\xspace}
\newcommand{\moderaterealrecompute}{\textcolor{editcolor}{1.35$\times$}\xspace}
\newcommand{\moderaterealreload}{\textcolor{editcolor}{1.38$\times$}\xspace}

\newcommand{\motivthroughputmax}{\textcolor{editcolor}{21.6\%}\xspace}
\newcommand{\motivthroughputmin}{\textcolor{editcolor}{6.3\%}\xspace}

\newcommand{\amdlongstepmean}{4.1$\times$\xspace}    %
\newcommand{\amdlongstepmax}{1.30$\times$\xspace}    %
\newcommand{\amdshortstepmean}{9.0$\times$\xspace}   %
\newcommand{\amdlatencyheavy}{1.12$\times$\xspace}             %
\newcommand{\amdlatencylightindividual}{1.28$\times$\xspace}   %
\newcommand{\amdlatencylight}{1.40$\times$\xspace}             %
\newcommand{\amdmoderaterealrecompute}{1.30$\times$\xspace}   %
\newcommand{\amdmoderaterealreload}{1.34$\times$\xspace}      %
\usepackage{tikz}
\usepackage{xspace}
\usepackage{enumitem}
\usepackage{amsmath}
\usepackage{cleveref}

\pptitlerunning{\infmem: Unified and Adaptive Memory Management for LLM Inference}

\begin{document}

\twocolumn[
\pptitle{\infmem: Unified and Adaptive Memory Management for LLM Inference}

\ppsetsymbol{equal}{*}

\begin{ppauthorlist}
\ppauthor{Yufei Gao}{uw}
\ppauthor{Shaoting Feng}{uw}
\ppauthor{Yi Pan}{ucb}
\ppauthor{Kan Zhu}{uw}
\ppauthor{Ziren Wang}{ucsd}
\ppauthor{Baris Kasikci}{uw}
\ppauthor{Stephanie Wang}{uw}
\end{ppauthorlist}

\ppaffiliation{uw}{University of Washington}
\ppaffiliation{ucb}{University of California, Berkeley}
\ppaffiliation{ucsd}{University of California, San Diego}

\ppcorrespondingauthor{Yufei Gao}{yufeig21@cs.washington.edu}

\ppkeywords{Machine Learning, }

\vskip 0.3in

\begin{abstract}
With growing model sizes and context lengths, inference for large language models (LLMs) in memory-limited settings is increasingly important.
Current serving engines statically allocate memory across model weights, KV cache and activations, and use a static offloading policy when memory is limited.
Because different workloads have different optimal memory allocations and offloading policies, static memory configuration leads to significant performance loss when serving variable workloads. 
We analyze the tradeoffs inherent to LLM inference memory allocation and present \infmem, a unified memory management system that dynamically offloads and reallocates engine memory to achieve up to \extremeshortstepmean
performance gain over the base inference engine. %
\end{abstract}
]

\printAffiliationsAndNotice{}  %

\section{Introduction}
\label{sec:introduction}

Frontier language models and context lengths have grown exponentially, while GPU memory capacity has increased much more slowly~\cite{memorywall}. GPU memory is especially expensive to scale, and consumer GPUs still offer only tens of gigabytes~\cite{nvidia2025blackwell, amd_rx9070xt}. To keep powerful models and long-context workloads usable and performant, we need to run them efficiently on memory-limited devices~\cite{powerinfer, sheng2023flexgen, alizadeh2024llmflashefficientlarge, strata2026}.

Offloading memory from the device to the host (CPU) memory enables execution of memory-hungry workloads on memory-limited devices.
Unlike techniques such as quantizaton~\cite{zhao2024atom}, compression~\cite{frantar2023sparsegpt}, and sparse attention~\cite{zhang2023h2o}, offloading fully preserves the workload semantics and unlike model parallelism, doesn't require additional hardware.

However, offloading shifts the bottleneck to the host-GPU interconnect. 
Therefore, an offloading system's performance depends on the bytes moved, the interconnect's bandwidth utilization across time, and the system's ability to efficiently schedule I/O. 
An offloading policy should try to expose as short a bubble as possible by: (1) overlapping as much memory movement with compute kernels as possible, and (2) choosing offload victims to make the best use of the GPU memory budget.

Designing such a policy is challenging.
First, allocation of the GPU memory budget among engine components has complex tradeoffs.
During LLM inference, the model weights, \kvcache, and activations all compete for the same GPU memory budget.
For example, reserving more activation memory can improve prefilling throughput and reduce time to first token (TTFT), but at the same time reduces \kvcache capacity and therefore reduces decoding throughput.
A similar tradeoff exists between model weights and \kvcache in extremely memory-constrained scenarios that require weight offloading. %
Current systems either push the decision of how to allocate this memory to users~\cite{vllmdocs, vllm2023, sglang}, or provide a way to derive the optimal offloading strategy based on model, hardware, and workload~\cite{sheng2023flexgen}, which can be brittle when extending to new applications.

Second, the optimal allocation depends on the workload, which can shift over time~\cite{burstgpt2025, splitwise2025}.
Factors such as request rate, input-output length, or simply a switch between prefill and decode stages, can all affect the optimal allocation.
Unfortunately, existing systems only support static per-component allocations and a static offloading schedule.
These can typically only be configured once at initialization time and remain fixed thereafter.
We show, for example, that a static policy tuned for one workload phase may cause another phase's TTFT to collapse or its throughput to drop by \motivthroughputmax.

To address these problems, we propose \infmem, a unified memory and offloading manager for LLM inference.
Unified management means that all component memory is managed together, allowing components to share the budget without user tuning or static partitioning.
Building on this, we introduce online offloading policies, allowing reallocation of memory across components at run time.

Unifying memory management across weights, \kvcache, and activations
raises three challenges.
First, unification requires a \emph{global view of all memory allocations and accesses}.
To move and reallocate memory across components at run time, a unified manager must know which tensors each operator uses and when, but inference engines spread allocations and accesses across engine code, model code, and kernel libraries.
A tensor-level view is also not sufficiently granular.
For example, engines typically preallocate the \kvcache as a single monolithic tensor, even though only blocks of it are used at a time. %
We address this by introducing a tensor-level tracer and leverage vendor-provided virtual GPU memory APIs to take over \kvcache management.

Second, the memory manager must support \emph{efficient offloading policies}.
Weights, \kvcache, and activations have different
access patterns and eviction costs.
Weights are read-only so a single copy in host memory can be reused across each step.
\kvcache are rewritten with each request so they must be copied back to host memory before being released from the GPU.
Activations are short-lived.
The replacement policy must weigh these against each other, since a poor choice can result in unnecessary PCIe traffic.
To support efficient offloading policies, we use engine hints to categorize different memory types, then design generic adaptive policies to handle different memory pressure scenarios.

Third, we must minimize the \emph{control plane
overhead}.
Current systems tailor their offloading systems to a fixed set of static policies, so they can minimize the additional bookkeeping needed.
A unified memory manager that supports arbitrary and dynamic policies must track residency for every operator.
This adds host-side work to each decoding step, which naively implemented, can leave the GPU idle. %
To minimize control plane overhead, \infmem supports CUDA graph integration and uses a combination of fast-path, batching, and asynchronous optimization methods.

\infmem is interoperable with existing serving engines but takes only a single parameter, the GPU memory capacity, and takes over all memory management inside the serving engine.
The resulting system achieves parity or improvement over the base hand-tuned serving engine by adapting memory allocation to the workload.
In extremely memory-constrained scenarios that require model weight offloading, vLLM with \infmem achieves \extremelatencylight and \extremelatencyheavy lower TPOT, and \extremelongstepmean and \extremeshortstepmean faster per-step time over vanilla vLLM \amdnew{on an NVIDIA GPU, with similar gains on an AMD GPU}, by dynamically allocating GPU memory between model weights and \kvcache. When memory can hold the model weights but limits how many requests can be admitted, \infmem improves vLLM’s throughput by \moderatesyntheticmin--\moderatesyntheticmax on synthetic workloads and \moderaterealrecompute on real-world datasets, by dynamically reallocating memory between the \kvcache and activations.
Thus, we contribute the following:

\begin{itemize}[noitemsep, topsep=0pt]
    \item A study of the impact of different memory allocation policies on different serving workloads
    \item Online offloading policies for dynamic reallocation of inference engine memory
    \item \infmem, a unified and adaptive memory manager for existing LLM inference engines
\end{itemize}

\section{Background}
\label{sec:background}

\subsection{Memory components of LLM inference}
\label{sec:background:mem_components}

\begin{figure}[t]
  \centering
  \includegraphics[width=0.9\columnwidth]{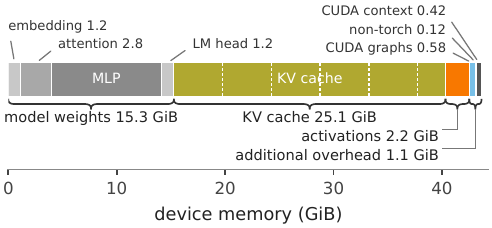}
  \vspace{-4mm}
  \caption{GPU memory breakdown when vLLM serves Qwen3-8B (BF16) on one RTX 6000 Ada at the default memory utilization of 0.9.}
  \vspace{-4.5mm}
  \label{fig:memcomponents}
\end{figure}

There are three memory components in LLM inference: model weights, \kvcache, and activations.
Each component has a different size, lifetime, and access pattern.

Weights have a fixed size, are read-only and are accessed once per engine step, layer by layer.
Text models have two weights that are accessed dependent on the inputs: the embedding layer which maps input tokens to hidden states during prefill, and the LM head, which projects the final hidden states to output logits during decode.

\kvcache for standard causal attention grows append-only per token and per request.
Modern serving frameworks such as vLLM~\cite{vllm2023} and SGLang~\cite{sglang} manage the KV cache with PagedAttention, which partitions memory into fixed-size blocks and allocates them on demand to reduce fragmentation.
Inference engines typically have one \emph{current batch} of requests that they are actively prefilling and/or decoding.
The \kvcache of requests in the current batch is accessed in a cyclic manner, layer by layer and once per engine step, similar to weights.
Requests outside of the current batch may have resident \kvcache that is retained but not accessed, for example to enable prefix caching.

Activations are transient and are allocated and deallocated within one engine step.
The peak memory usage for activations depends on the number of tokens in the current batch.
The current batch can be made up of multiple tokens from the same request, i.e.~for prefill, or one token each from a different request, i.e.~for decode.
Thus, commonly, prefill batch size is limited by activation memory while decode batch size is limited by \kvcache memory.

\subsection{How serving engines partition GPU memory}
\label{sec:background:mem_partition}

We use vLLM as a running example throughout this paper. It is one of the most widely deployed LLM serving engines, and its approach to memory management, which partitions GPU memory once at startup, is shared by other engines such as SGLang. vLLM initializes memory in three steps.

At startup, the serving engine partitions GPU memory ($M_{\text{GPU}})$ in a fixed sequence. 
It first loads the model weights~($M_{\text{weights}}$). 
It then estimates activation memory by performing a profiling run with a dummy batch, sized to the user-configured maximum batched-token limit; the peak memory footprint is reserved for future activations~($M_{\text{act}}$).
If CUDA graphs are enabled, it additionally estimates the memory the captured graphs will occupy by capturing a small sample of shapes and extrapolating to the rest~($M_{\text{graph}}$).
The remaining memory is pre-allocated as a single tensor, which is treated as a pool of \kvcache blocks~($M_{\text{KV}}$).
Dynamic memory allocation can cause fragmentation and lead to out-of-memory errors even when sufficient total memory is available; thus inference engines typically cap to a fraction ($u$, default around 0.9 in vLLM and SGLang) of the total GPU memory.

The total memory then breaks down as:

\begin{equation}
  u \cdot M_{\text{GPU}} = M_{\text{weights}} + M_{\text{act}} + M_{\text{graph}} +  M_{\text{KV}},
  \label{eq:kv-budget}
\end{equation}
Once this sequence completes, the partition among weights, activations, CUDA graphs, and the \kvcache remains fixed for the lifetime of the engine. 
An example partitioning is shown in \Cref{fig:memcomponents}.

\begin{figure}[t]
  \centering
  \includegraphics[width=0.8\columnwidth]{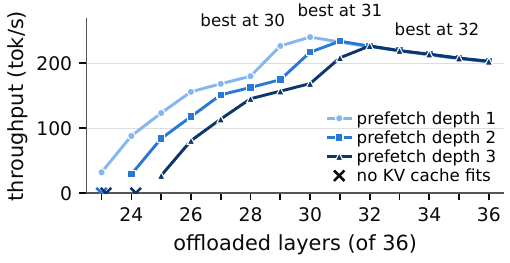}
  \vspace{-4mm}
  \caption{Throughput of vLLM upon different offload configurations.
  \vspace{-6mm}
 }
  \label{fig:motiv-weight-kv1}
\end{figure}

\subsection{Analysis: When memory is constrained}
\label{sec:motivation}

We next characterize the tradeoffs among engine components and show that the best memory configuration depends on the workload.
Because existing engines fix the partition at startup, any single configuration becomes suboptimal as the workload shifts.

\amdnew{We run all experiments on two machines. The first is a server with two Intel Xeon Platinum 8480+ CPUs (112 cores in total), 1\,TB of DRAM, and two NVIDIA RTX 6000 Ada Generation GPUs (48\,GB GDDR6 each, PCIe). The second is a server with two AMD EPYC 7V13 CPUs (128 cores in total), 512\,GB of DRAM, and four AMD Instinct MI210 GPUs (64\,GB HBM2e each, PCIe 4.0), running ROCm 7.2. We evaluate Qwen3-8B served in BF16 on a single GPU of each server. We use vLLM at commit \texttt{ea17af64b} as a representative example, with the same commit and the same \infmem code on both machines.}

\subsubsection{Case 1: Model weights vs.~\kvcache}
\label{sec:motivation:weight-kv}

In cases where the weight size itself is too large that it and the current request context cannot fit in the available GPU budget, vLLM supports static weight offload.
We evaluate vLLM's ``prefetch backend'', which allows the user to specify a layer group size, how many layers to offload out of each group, and a prefetch depth.\footnote{vLLM also supports an offloading backend based on CUDA Unified Virtual Addressing (UVA), but it performed significantly worse in all settings due to repeated fetches from CPU memory.}
Under a static partitioning scheme, more weights offloaded means less \kvcache reserved.

We demonstrate this tradeoff in Figure~\ref{fig:motiv-weight-kv1}, which shows the throughput of vLLM serving across different offload configurations (dataset: 32 synthetic requests, 500 input tokens, uniformly distributed over 50 and 150 output tokens).
Offloading too few layers doesn't leave sufficient memory for concurrent requests' \kvcache while offloading too many layers adds unnecessary PCIe traffic.
The overall best performance is thus reached in the middle ground, at 30 layers offloaded with prefetch depth 1.
Figure~\ref{fig:motiv-weight-kv1} also shows that increasing prefetch depth, at the cost of a larger staging buffer and a smaller \kvcache, does not help.

\begin{figure}[t]
  \centering
  \includegraphics[width=0.75\columnwidth]{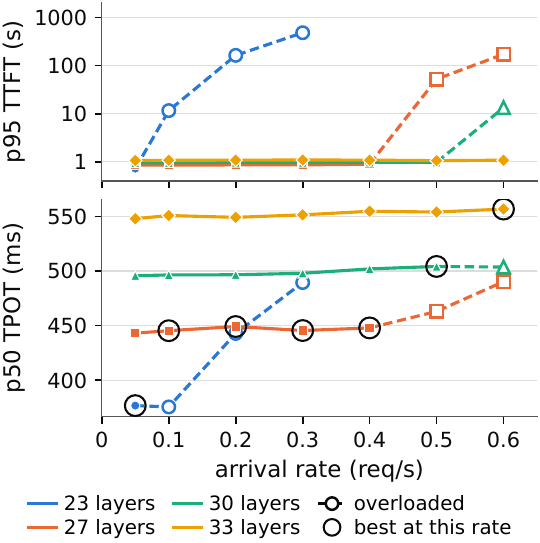}\\
  {\small \amdnew{(a) NVIDIA RTX 6000 Ada}}\\[1mm]
  \includegraphics[width=0.75\columnwidth]{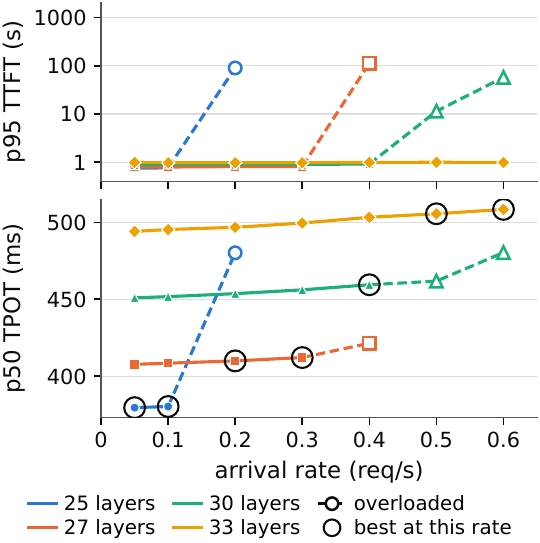}\\
  {\small \amdnew{(b) AMD Instinct MI210}}
  \caption{Steady state p95 TTFT and p50 TPOT for different numbers of layers offloaded with an increasing load pressure\amdnew{, on the Ada (a) and the MI210 (b)}. Hollow markers and dotted lines indicate that a configuration cannot sustain the load anymore.
  Circled config shows the best offload config for different arrival rates.}
  \label{fig:motiv-weight-kv2}

\end{figure}

Navigating this tradeoff is made even more complex when considering different workload factors.
For example, Figure~\ref{fig:motiv-weight-kv2} shows vLLM's p95 time to first token (TTFT) and p50 time per output token (TPOT) under different request arrival rates \amdnew{on both GPUs}, with input-output lengths sampled from ShareGPT~\cite{sharegpt2023}.
We vary the number of weights offloaded to show how the best offloading configuration (circled) changes based on request arrival rate.
\amdnew{This sweep is also the calibration we use to pick the vLLM baselines for the same workload in \S\ref{sec:evaluation:wl1}.}

\amdnew{On the Ada (top),} Figure~\ref{fig:motiv-weight-kv2} shows that
TTFT collapses under 23, 27, and 30 layers offloaded at 0.1, 0.5, and 0.6\,req/s respectively.
This is because the available \kvcache capacity is too low for the current batch at those request rates.
\amdnew{On the MI210 (bottom), 25, 27, and 30 layers collapse at 0.2, 0.4, and 0.5\,req/s, so 27 and 30 layers give out one rate step earlier than on the Ada.}
\amdnew{At the same budget, the MI210 leaves about 0.65\,GiB less memory for the \kvcache than the Ada, so each configuration holds fewer requests.}
Thus, the offloading configuration that achieves the best sustainable TPOT shifts with the arrival rate.
This demonstrates how no single offloading configuration serves all request rates well \amdnew{on either GPU}: as resident layers increase, \kvcache size decreases and the system can no longer sustain higher request rates.

\begin{figure}[t]
  \centering
  \includegraphics[width=0.77\columnwidth]{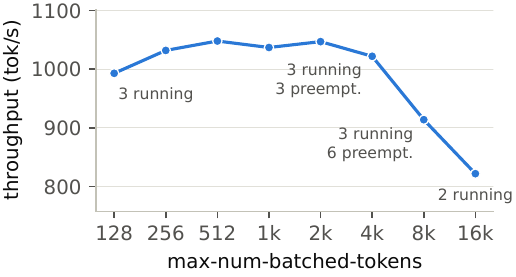}
  \vspace{-4mm}
  \caption{Throughput versus the max batched-tokens number parameter. Annotations show the number of running requests in a batch and preempting behaviors.}
  \vspace{-5mm}
  \label{fig:motiv-act-kv1}
\end{figure}

\subsubsection{Case 2: Activations vs.~\kvcache}
\label{sec:motivation:act-kv}

When GPU capacity is enough to comfortably fit model weights, either activation memory or \kvcache becomes the limiting factor for serving concurrent requests.
When \kvcache is plentiful, vLLM admits requests into the current batch according to user-configured capacity limits, including the maximum number of batched tokens (\emph{mnbt}) and maximum number of concurrent requests.
When \kvcache is limited, the engine will only admit a request into the current batch if its new prefill tokens don't exceed the total \kvcache budget.
If the current batch later exceeds \kvcache capacity due to decode tokens, the engine preempts requests to be readmitted when memory is available.
In this case, the engine either recomputes the preempted request, or, when \kvcache offloading is enabled, reloads the prefix from lower tiers of memory like host or disk.
vLLM supports both native offloading and independent KV offload connectors like LMCache~\cite{cheng2025lmcache} or Mooncake~\cite{mooncake}.

Adjusting the maximum batched-token number (\emph{mnbt}) knob decides the memory available for activations vs.~\kvcache.
More activation memory results in higher prefill throughput but less \kvcache capacity, which can in turn add overhead in the form of recomputation, prefix reload, or lower decode batch sizes.
Similar to \S\ref{sec:motivation:weight-kv}, the best offload configuration for a given workload must balance activation memory and \kvcache.

We demonstrate this in Figure~\ref{fig:motiv-act-kv1}, which shows throughput over different values for \emph{mnbt}, the proxy for the reserved activation memory (dataset: 9 synthetic requests with 32K input and 2K output tokens).
Throughput is the highest on a plateau from 512 to 2048 tokens and falls on both sides.
Below this threshold, the cost stems from low prefill efficiency from the small batch size, which is limited by \emph{mnbt}.
Above this threshold, the cost stems from excessive request preemptions and again a smaller batch size, this time limited by \kvcache.
In this memory-constrained setting, a 1.3\,GiB smaller \kvcache, which is only 4\% of the total budget, stop the current batch from admitting a third request.

\begin{figure}[t]
  \centering
  \includegraphics[width=0.77\columnwidth]{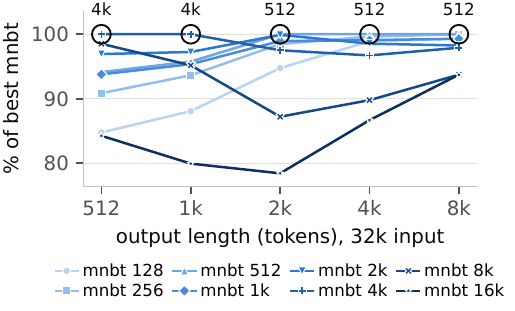}
  \vspace{-3mm}
  \caption{Relative throughput versus the max batched-token number (mnbt). Workload is decode heavier from left to right. The best config is annotated at the top for each output length.}
  \vspace{-6mm}
  \label{fig:motiv-act-kv2}
\end{figure}

Furthermore, different workloads favor different memory partitions.
In Figure~\ref{fig:motiv-act-kv2}, we show that as request output length increases and therefore become more decode-heavy, the best \emph{mnbt} configuration shifts from 4K to 512.
The difference in throughput between the best and worst configuration for each workload ranges from \motivthroughputmin to \motivthroughputmax.

Thus, no single configuration is always the best.
This phenomenon can occur both during workload changes, as requests arrive with different input-output shapes, as well as within a single workload, when the engine shifts between prefill and decode.
To achieve maximum efficiency, we must therefore dynamically repurpose memory reserved for activations to \kvcache and vice versa.

\section{Design}
\label{sec:design}

\Cref{sec:background} motivates the need for adaptive and elastic memory management.
To achieve this, we propose \infmem to unify and orchestrate all memory usage in the system.
We then introduce flexible offloading policies that adaptively reallocate memory among different components.

\infmem is designed to complement existing serving systems.
This presents several challenges:
(1) enabling unified management of memory across the components of an existing inference system,
(2) designing efficient offloading policies for different scenarios, and
(3) minimizing control plane overheads arising from unified memory management.

We address (1) by introducing a tensor-level tracer~(\Cref{sec:design:tracing_core}), which allows us to offload memory at tensor granularity.
We further leverage vendor-provided virtual GPU memory APIs to take over management of the engine's monolithic KV cache tensor~(\Cref{sec:design:vmm_kvcache}).
Each of these solutions introduces control plane overheads due to fine-grained tensor- or KV cache page-level system operations; we address (3) through a combination of fast-path and asynchronous optimizations for memory management operations.

\begin{figure}[t]
\begin{center}
\centerline{\includegraphics[width=\columnwidth]{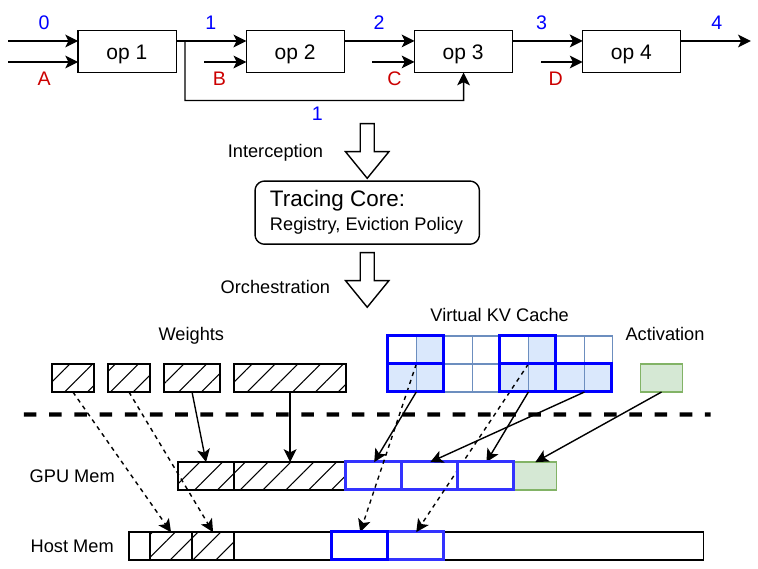}}
\caption{System overview of \infmem. Tracing core intercepts running operators, and orchestrates memory under unified pool.}
\vspace{-9.8mm}
\label{fig:design_overview}
\end{center}
\end{figure}

We address (2) by first analyzing the access patterns used by different scenarios ranging from extreme memory pressure to moderate memory pressure.
We then design generic and adaptive offloading policies based on the different access patterns~(\Cref{sec:design:policy:eviction}).
We also discuss the implications of a host memory-backed \kvcache on the serving engine's existing policies for request admission and preemption~(\Cref{sec:design:policy:admission}). The system overview is shown in~\Cref{fig:design_overview}.

\subsection{Unified memory management}
\label{sec:design:tracing_core}

\subsubsection{Tensor-level management}
\label{sec:design:tracing_core:general}

First, we need a global view of all memory allocations and accesses.
The most generic way to achieve this is to intercept at tensor granularity.
We achieve this by building on the PyTorch framework~\cite{pytorch}, which is the foundation for most popular serving engines and which provides tracing at the PyTorch function level.
This allows \infmem to insert hooks at tensor operator granularity (e.g., a matmul), which we use to maintain the current resident memory, track tensor inputs and outputs of each operator, and schedule tensors for offloading and reloading.

\begin{figure}[t]
\begin{center}
\centerline{\includegraphics[width=\columnwidth]{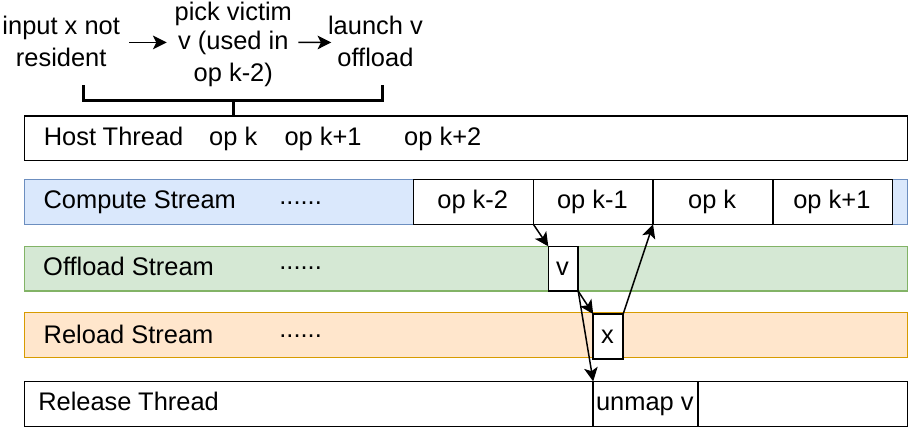}}
\caption{Example timeline demonstration of the tracer orchestrating memory management. Host thread detects an input x of operator k not on GPU. \infmem core picks the victim v for offload, which is used by operator k-2. Then launches offloading of v, and reloading of x. Dependency is shown by arrows.}
\label{fig:design_timeline}
\vspace{-9mm}
\end{center}
\end{figure}

Concretely, the \infmem tracer keeps a registry of each current tensor memory allocation (known as a ``storage'' in PyTorch).
For each allocation, \infmem records its size, current location (host vs.~device), a recency stamp, and the status of the last operation that accessed it (pending vs.~finished).
\infmem also stores the allocation's \emph{class}, which acts as a hint for the offloading policy.
The class can be one of model weights, \kvcache, or activations.
For new model definitions, only tensors in the model weights class need to be explicitly specified; \kvcache and activation memory is implicitly classified by the inference engine.

\infmem provides the inference engine with the illusion of larger GPU memory than is physically available.
To do so, it provides two guarantees: (1) all inputs for a GPU operator are resident when the operator executes, and (2) the total GPU-resident tensors fall under the user-specified GPU capacity.
In particular, at run time upon each operator call, we lookup the tensors used by the operator, initiate reload from host to device if any of them is not ready on the GPU, and schedule the operator call to execute after the reload completes~(\Cref{fig:design_timeline}).
If there is not enough GPU memory available for a tensor reload, we first select a victim from the current resident tensor set according to the policy. Victims in the model weights class can be discarded, because weights are immutable; otherwise, the tensor is offloaded to host memory. We utilize the CPU-GPU execution gap to achieve overlapping between memory offloading, reloading, and operator execution. %

\paragraph{CUDA graph support.}
Tensor-level tracing is generic and convenient for integration with existing systems, but is also more granular than necessary and can add non-negligible control plane overhead.
Conveniently, existing inference engines must also avoid tensor-level execution to minimize control plane overheads.
In particular, popular inference engines use compilation to avoid eager execution of unfused operators and NVIDIA's CUDA graphs (HIP Graphs on AMD) to capture and replay multiple kernels at once.
Thus, we build on top of such technologies (piece-wise graph in vLLM) to amortize tensor-level tracing cost by providing graph-level tracing.
To support it, we register virtual addresses for all model weights at graph capture time; at graph execution time, \infmem then ensures that offloaded weights are reloaded to the same virtual addresses.

\subsubsection{KV Cache management}
\label{sec:design:vmm_kvcache}

\kvcache management in popular serving engines follows PagedAttention as proposed by vLLM~\cite{kwon2023efficient}. Conceptually, \kvcache is stored in small non-contiguous blocks and blocks are allocated to different requests. In concrete implementations, the \kvcache is a large tensor reserved to its desired size, and the engine performs custom memory management on views into this tensor.
Thus, tensor-level tracing would see the \kvcache as one large tensor whose internal paged structure is invisible, and could only choose to offload or reload the entire \kvcache instead of offloading at request- or page-level granularity. %

Unfortunately, gaining visibility into the monolithic \kvcache tensor is not trivial. While the inference engine could be modified to use many page-level tensors instead of one monolithic tensor, third-party kernel implementations also take in the entire \kvcache tensor, along with an index to lookup the blocks to use.
Rewriting all kernels to also use page-level memory access is not maintainable.
Therefore, we must maintain the monolithic shape of the \kvcache while peeking into its internal structure.

We use vendor-provided virtual memory to preserve the illusion of a monolithic \kvcache tensor while intercepting its internal memory management.
\infmem breaks the virtual \kvcache tensor into ``chunks'', each containing possibly multiple \kvcache blocks, and manages the mapping between virtual and physical chunks~(\Cref{fig:design_overview}).
Mapped virtual chunks are resident on the GPU memory, and \infmem ensures that all unmapped chunks are backed by host memory.
To ensure that the expected \kvcache blocks are resident upon attention kernel execution, \infmem exposes API hooks that the serving engine can use to register block IDs; \infmem then uses these to trace block-level accesses.

\subsection{Policy}
\label{sec:design:policy}

\subsubsection{Eviction Policy}
\label{sec:design:policy:eviction}
The optimal offloading policy depends on the workload.
We categorize workloads based on their level of memory pressure, analyze the access patterns in each category, and provide a generic policy for each category that maximizes offloading performance.

\paragraph{Extreme vs.~moderate memory pressure.} First, we observe that in cases with extreme memory pressure,
offloading the model weights is the most efficient.
This is because model weights are immutable, and often comprise of large contiguous tensors, in contrast to \kvcache blocks and activation tensors that can be scattered.

On the other hand, under moderate memory pressure, when the GPU memory comfortably fits the model weights but not the \kvcache for all concurrent requests, only a small amount of memory is missing at a time: room for a new \kvcache chunk, or for the activations of a prefill step.
Here the cheapest victim is whichever allocation frees just enough memory and will not be needed again for the longest time, regardless of whether it holds weights or \kvcache.
Thus, we provide two policies: a weight-prioritized policy for extreme memory pressure and a cycle-fit policy for moderate memory pressure.

Next, we examine the access patterns in LLM inference to design a generic policy that produces the desired offloading behavior for each category.

\paragraph{Cold-first policy.}
In all cases, we first evict cold memory that hasn't been touched since the previous step. These correspond to \kvcache for finished or preempted requests. %
\infmem relies on a pre-step hook called by the engine and maintains a global counter. It stamps every tensor access with the counter and compares the stamp to the current count to determine coldness. 
If cold memory is not sufficient to make space, we next follow either the weight-prioritized policy or the cycle-fit policy.

\paragraph{Weight-prioritized and cycle-fit policies.}
Weights and \kvcache of the running batch follow a cyclic access pattern: every step touches them in the same layer order, so the most recently used allocation is the one needed farthest in the future.
The weight-prioritized policy walks resident allocations in MRU order and first looks for weights whose size exactly matches the space needed, which works well because most layers are identical. If these do not cover the request, a second pass evicts weights of any size, and only if no weight is eligible does it evict other allocations.
The cycle-fit policy does not distinguish allocation classes. It considers only the allocations the current step has already used, and among them evicts the one closest in size to the space needed (best fit), breaking ties in MRU order. If no single allocation is large enough, or if smaller allocations together overshoot the request by less, it instead evicts a group of smaller allocations, taken in MRU order until their combined size covers the request.

\subsubsection{Request Admission Policy}
\label{sec:design:policy:admission}
A side effect of using \infmem is that the \kvcache according to the inference engine may appear much larger than the physical memory available.
This is intentional because it allows the engine to automatically spill \kvcache to host memory.
However, the default request admission policy in current inference engines would keep requests in the current batch as long as their combined context doesn't exceed the \kvcache capacity.
With this policy, a naive \infmem integration would cause excessive slowdowns from keeping all requests in the current batch even when their total \kvcache exceeds available GPU memory.

To avoid this, we modify the base inference engine to differentiate the two caps used for batch formation.
First is the engine's existing admission cap, which decides whether to \emph{admit} a new request into the current batch: the \kvcache blocks required by the new request's prefill tokens must fit under this cap. 
vLLM sets this to the \kvcache capacity to ensure space for the maximum batched tokens' activations.

Since \infmem allows dynamic repurposing of the activation reservation and and automatically evicts allocations to host memory when the \kvcache outgrows GPU memory, we set a larger admission cap than vLLM for moderate memory pressure cases. Instead of subtracting the max batched-token activations, which is too conservative, we subtract the max \emph{decode} batch activation size. The number is taken from the largest batch size of captured CUDA graphs.
We then set an additional cap, the \emph{retention cap}, for \emph{keeping} a running request in the current batch. If this cap is exceeded, the engine preempts requests.

For this approach to be worthwhile, the value for the retention cap must be appropriately tuned.
If it is set too high, then the additional paging cost will outweigh the benefit of the engine using a larger running batch.
We present an analytical model for setting the retention cap.

Paging cost is bounded by the PCIe link: in one step the link can move at most its bandwidth multiplied by the step's duration time, and each moved byte has to be offloaded and reloaded for \kvcache.
Thus, we set the retention cap at the admission cap plus the extra allowable bytes moved:
\begin{equation}
  \begin{aligned}
    T_{\text{step}}         &= (M_{\text{weights}} + M_{\text{KV}}) / \beta_{\text{HBM}}, \\
    \text{cap}_{\text{adm}} &= u \cdot M_{GPU} - M_{\text{weights}} - M_{\text{graph}} - A', \\
    \text{cap}_{\text{ret}} &= \text{cap}_{\text{adm}} + T_{\text{step}} \cdot \beta_{\text{link}} / 2,
  \end{aligned}
  \label{eq:caps}
\end{equation}

with
$A'$ being the activation size for maximum decode batch, 
and $\beta_{\text{link}}$, $\beta_{\text{HBM}}$ being the probed link and HBM bandwidths. We estimate the step time $T_{step}$ based on how many bytes a decode step reads from HBM (the weights plus the full \kvcache), so the cap is known at startup.

\section{Implementation}
\label{sec:implementation}

\infmem is implemented in C++ with a thin Python frontend for the PyTorch tracer~(\Cref{sec:design:tracing_core:general}).
Here, we summarize the implementation considerations for integrating \infmem into an existing inference engine, using vLLM as an example.

\paragraph{Changes in vLLM.}
The main change to vLLM is to intercept \kvcache management~(\Cref{sec:design:vmm_kvcache}).
We substitute the engine's original \kvcache allocation with the virtual \kvcache.
Then, at every step and attention operation, we call \infmem APIs to indicate which blocks are active.

One issue is that the CUDA driver's minimum unit for virtual memory mapping may differ from the \kvcache block size used by the engine.
Thus, each chunk that we offload may contain multiple \kvcache blocks, and not all blocks in an offloaded chunk may be used.
On our evaluation setup, the chunk size is 2\,MiB and the per-layer \kvcache block size is 64\,KiB.
To reduce fragmentation and false sharing of chunks, we replace vLLM's LRU scheduling policy for \kvcache block allocation with chunk-aware scheduling.
When allocating new blocks for a request, \infmem prioritizes allocating from the most-occupied chunks.

\paragraph{CUDA and ROCm implementation.}
We utilize NVIDIA's virtual memory management APIs to implement the virtual \kvcache~(\Cref{sec:design:vmm_kvcache}) and CUDA graph support~(\Cref{sec:design:tracing_core:general}).
We use CUDA streams to overlap offloading and reloading with device execution and CUDA events for synchronization~(\Cref{fig:design_timeline}).
ROCm exposes the same virtual memory calls (\texttt{hipMemCreate}, \texttt{hipMemMap}, \texttt{hipMemSetAccess}) and HIP graphs, so the support to AMD GPUs replaces the driver calls behind a thin compatibility header and leaves the tracer, the policies, and the vLLM integration unchanged.
The one difference that matters is the mapping granularity: the MI210 driver reports 4\,KiB rather than the 2\,MiB of NVIDIA GPUs.
Taking this value from the driver would cost one mapping call (about 40\,$\mu$s on the MI210) per 4\,KiB chunk, \infmem therefore applies a 2\,MiB floor to its chunk size.

\paragraph{Minimizing control plane overhead.}
Existing inference engines used fixed offloading policies and static memory partitions per component, so they incur minimal overhead in memory management operations.
In contrast, \infmem supports generic offloading policies and elastic memory partitions per component, so minimizing control plane overhead is critical.

Tracer-level overhead can be mostly eliminated in LLM inference by enabling CUDA graphs~(\Cref{sec:design:tracing_core:general}), which is on by default in popular inference engines.
To reduce the overheads of the generic tensor-level tracer, we introduce tiered execution for \infmem operations, including a fast path to to skip operators that don't touch GPU data, such as tensor metadata operations, and an optimized path for read-only operators.

The other main source of overhead is synchronous system operations on the critical path.
Some tracer-level overhead can be hidden with sufficient CPU-GPU overlap.
Virtual \kvcache management introduces many virtual chunks and the mapping and unmapping operations can add significant overhead; we resolve these by keeping a pool of virtual handles and moving unmapping operations to a separate dedicated thread (Figure~\ref{fig:design_timeline}).
\section{Evaluation}
\label{sec:evaluation}

\begin{figure}[t]
    \begin{center}
    \centerline{\includegraphics[width=0.8\columnwidth]{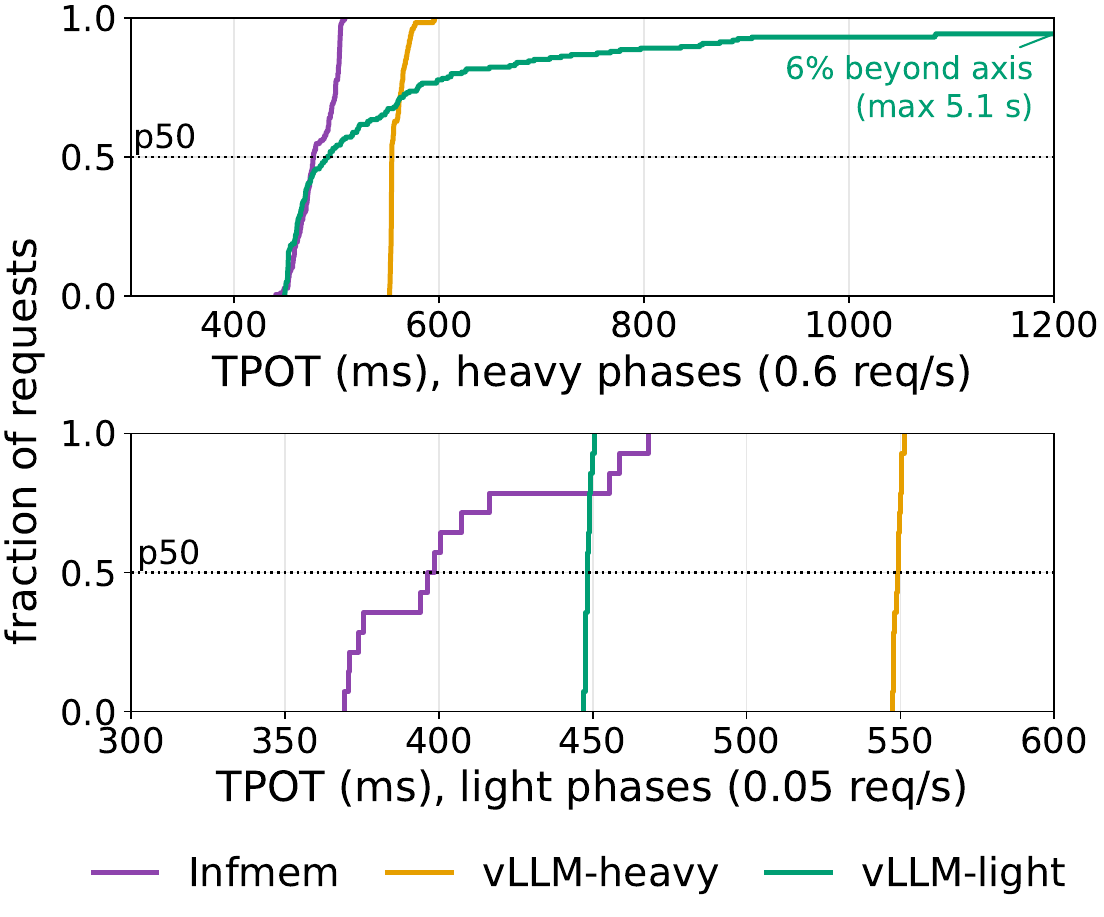}}
    {\small \amdnew{(a) NVIDIA RTX 6000 Ada}}\\[1mm]
    \centerline{\includegraphics[width=0.8\columnwidth]{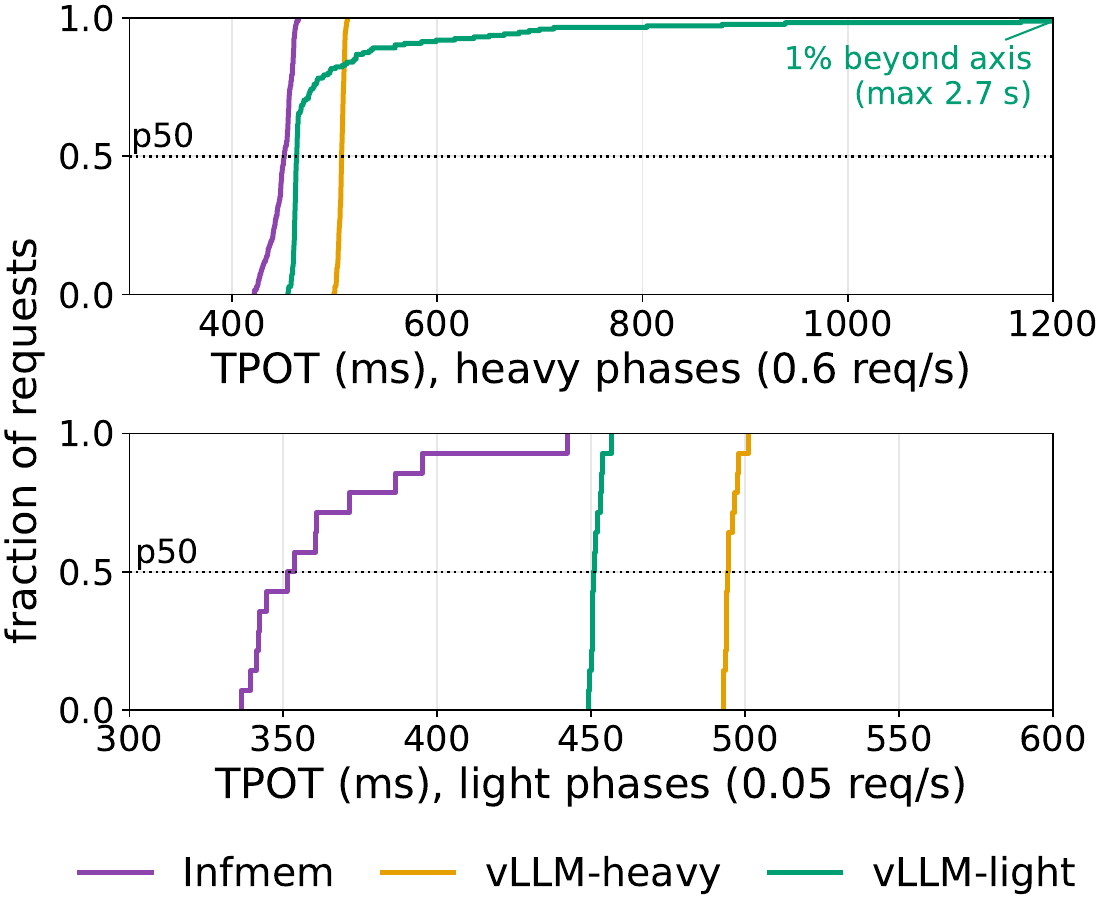}}
    {\small \amdnew{(b) AMD Instinct MI210}}
    \vspace{-3mm}
    \caption{CDF of TPOT of heavy and light phases for the two baselines \amdnew{and \infmem, on the Ada (a) and the MI210 (b)}. Median marked in the figure.}
    \vspace{-9mm}
    \label{fig:wl1-eval-barchart}
    \end{center}

\end{figure}
In this section, we evaluate \infmem on three memory-constrained inference workloads that span a spectrum of memory pressure, from severe to moderate. The first two workloads correspond to the trade-off between weight offloading and \kvcache capacity (severe, \S\ref{sec:motivation:weight-kv}), while the third corresponds to the trade-off between \kvcache capacity and activation memory (moderate, \S\ref{sec:evaluation:wl3}).
In each case, we show how \infmem: (a) achieves similar or better performance as the baseline by using a more flexible offloading strategy, and (b) achieves further gains on changing workloads by dynamically adapting its offloading strategy.

All evaluations are done with Qwen3-8B in BF16 precision \amdnew{on both machines of \S\ref{sec:motivation}, the RTX 6000 Ada and the MI210}. The baseline is fixed to commit \texttt{ea17af64b} of vLLM, and \infmem means the \infmem-vLLM integration on the same commit. All evaluations are run with CUDA Graph enabled \amdnew{(HIP Graph on the MI210)}.
\amdnew{At the same memory budget, the MI210 leaves about 0.65\,GiB less memory for the \kvcache than the Ada, because its runtime takes more space. The vLLM baselines on the MI210 therefore offload more layers for the same workload, as noted in each case.}

\subsection{Case 1: Insufficient memory for weights}
\label{sec:evaluation:wl1}

In this workload, we show how \infmem adapts to request arrival rate changes when the capacity is not enough to store the entire model weights.
As shown in \Cref{sec:motivation:weight-kv}, higher request arrival rates require more weight offloading to sustain performance.
We compare against the weight offloading strategy used by vLLM described in \Cref{sec:motivation:weight-kv}

\paragraph{Setup.}
We set capacity budget to 8\,GiB, roughly half of the total model weight size (15.3\,GiB). 
We draw requests randomly from ShareGPT, taking the first user prompt and capping the output to the length of the first reply to speed up the experiment. 
The sampled requests have an input length of mean 99, p50 28, and p99 851 tokens and output length of mean 254, p50 243, and p99 512 (capped 512) tokens. 
We generate Poisson arrivals with a rate alternating between a heavy (0.6\,req/s) and a light (0.05\,req/s) level every 300s for two cycles (in total 1200\,s, 374 requests).

Because the vLLM baseline uses a static offloading strategy, it requires tuning to find the best configuration for each phase.
\amdnew{We pick two configurations from the rate sweep in Figure~\ref{fig:motiv-weight-kv2}:} ``vLLM-light'' \amdnew{(27 layers offloaded on the Ada, 30 on the MI210)}, which achieves the best sustainable latency for the light phase but cannot sustain the load in the heavy phase\footnote{Fewer layers would give a better performance in the light phase alone, but the backlog from the heavy phase never clears, and the light-phase requests wait for minutes.}, and ``vLLM-heavy'' \amdnew{(33 layers offloaded on both GPUs)}, which achieves the best sustainable latency for the heavy phase.
\amdnew{On the MI210, vLLM-light is therefore 30 layers and vLLM-heavy 33 layers: vLLM-light offloads three more layers than on the Ada because the MI210's \kvcache pool is smaller at the same budget, while 33 layers is the fewest that hold the heavy phase without queueing on either GPU.}

\paragraph{Results.}
Figure~\ref{fig:wl1-eval-barchart} shows the TPOT per light and heavy phase \amdnew{on both GPUs}.
First, in each individual phase, \infmem outperforms the best sustainable vLLM baseline: it achieves a p50 TPOT that is \extremelatencyheavy faster than vLLM-heavy during the steady heavy phase and \extremelatencylightindividual faster than vLLM-light during the steady light phase \amdnew{on the Ada, and \amdlatencyheavy and \amdlatencylightindividual faster on the MI210}.
\infmem outperforms each baseline individually because \infmem harvests the idle \kvcache pool when a step is not at its peak of \kvcache live set.

\begin{figure*}[t]
  \centering
  \includegraphics[width=0.8\textwidth]{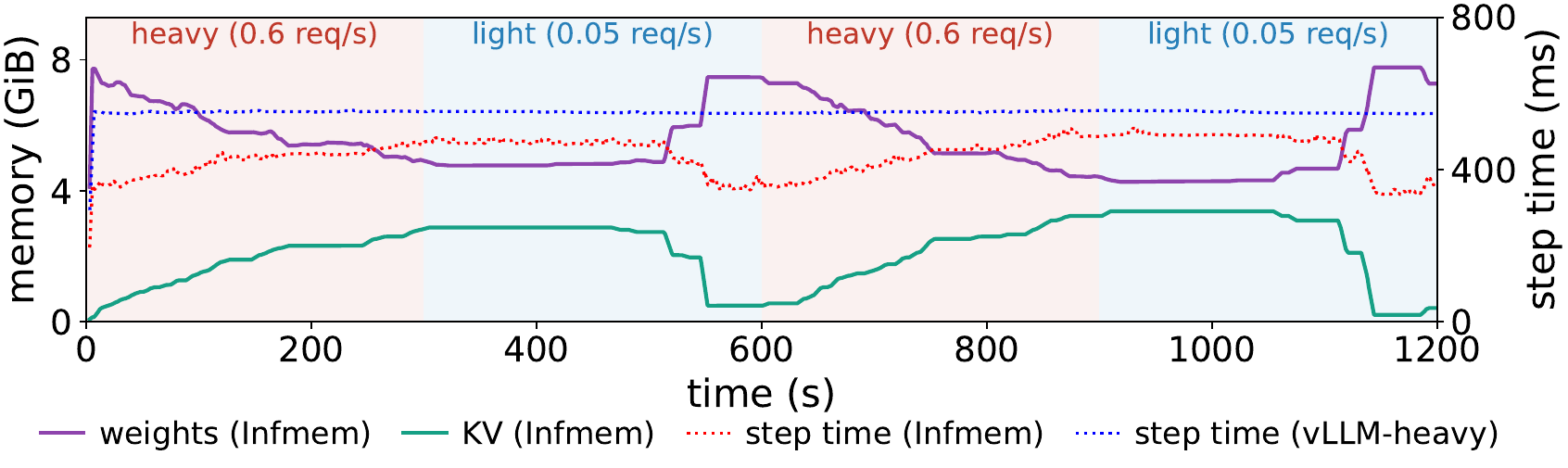}
  \vspace{-2mm}
  \caption{\infmem resident weight and \kvcache size, as well as baseline and \infmem step time over time. Background color indicates heavy and light phase shifts.}
  \vspace{-2mm}
  \label{fig:wl1-eval-timeline}
\end{figure*}

Second, unlike the baselines, \infmem is able to adapt to a shift between heavy and light phases. \infmem achieves a p50 TPOT that is \extremelatencylight \amdnew{(Ada) and \amdlatencylight (MI210)} faster than vLLM-heavy (the general best baseline) in the light phase.
\Cref{fig:wl1-eval-timeline} shows a timeline of \infmem's resident weights and \kvcache size, as well as \infmem vs.~vLLM-heavy's step time\amdnew{, on the Ada}.
Here, we only compare to vLLM-heavy because vLLM-light cannot sustain the request load during the heavy phase.
\amdnew{The timeline and the step time breakdown below are shown for the Ada only.}

vLLM-heavy uses a static memory partition for weights, so its step time remains fixed.
In contrast, \infmem's step time scales smoothly with the request load.
\infmem's resident weight size declines during the first heavy phase due to request \kvcache building up.
As these requests finish during the subsequent light phase, their \kvcache is freed, allowing room for more weights again.
This pattern repeats over the next cycle.
Thus, \infmem is able to adapt the engine's memory usage and therefore its step time based on the current request load.

\begin{figure}[t]
    \begin{center}
    \centerline{\includegraphics[width=0.9\columnwidth]{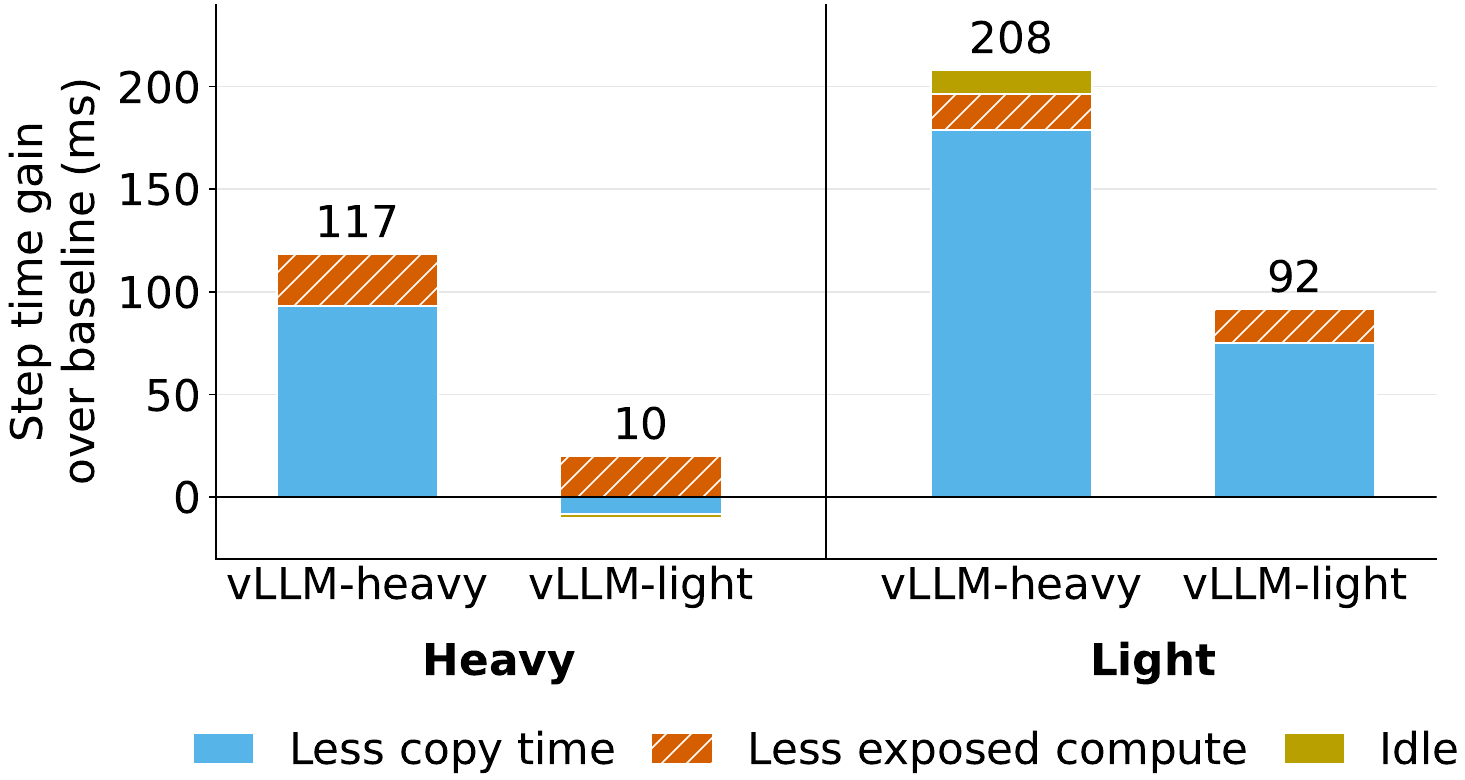}}
    \vspace{-3mm}
    \caption{Breakdown of \infmem's per-step time gain over each vLLM baseline, from 10 profiled decode steps per system. \emph{Less copy time}: reduction in time a weight copy is in flight. \emph{Less exposed compute}: reduction in compute not hidden under a copy. The number above each bar is the total gain. Light is measured after the heavy phase's requests have drained.}
    \vspace{-5mm}
    \label{fig:wl1-step-breakdown}
    \end{center}
\end{figure}
\paragraph{Step time breakdown.}

To see where \infmem's per-step gain comes from, we profile 10 decode steps of each system with Nsight Systems in the heavy phase and in the light phase after the heavy phase's requests have drained, and attribute the difference in step time to copy time, compute not under a copy, and idle time (Figure~\ref{fig:wl1-step-breakdown}).
The main effect is how many weight bytes each system copies per step, which depends on how much memory the live \kvcache leaves for weights. A smaller effect is overlap: \infmem runs most of its compute while a weight copy is in flight, whereas vLLM's prefetch backend overlaps less than 1\,ms.

\emph{Light phase.} Few requests are live, so part of either baseline's \kvcache pool sits empty, and \infmem fills that space with weights. It copies 8.2\,GiB per step, against 11.9\,GiB for vLLM-heavy and 9.7\,GiB for vLLM-light, making its step 208\,ms and 92\,ms shorter, respectively; 82--86\% of each gain is less copy time and the rest is overlap.

\emph{Heavy phase.} vLLM-heavy's pool is sized for the heavy phase's peak, but the live \kvcache is usually below it, so \infmem copies 10.1 instead of 11.9\,GiB per step, and its step is 117\,ms shorter.
Against vLLM-light, the step is only 10\,ms shorter, but \infmem decodes a 24\% larger batch (57 vs.\ 46 running requests at the median). The heavy load needs slightly more \kvcache than vLLM-light's pool holds. \infmem evicts weights only while the \kvcache is above the size of vLLM-light's pool, copying just 0.4\,GiB more per step, whereas vLLM-light's pool stays full: it preempts running requests 329 times and queues new ones, which shows up in the TPOT tail (Figure~\ref{fig:wl1-eval-barchart}).

\subsection{Case 2: Insufficient memory for weights and one request's \kvcache}
\label{sec:evaluation:wl2}

In this workload, we show how \infmem adapts its offloading strategy for different request lengths, where the weights plus a single request's \kvcache may exceed GPU capacity.

\paragraph{Setup.}
We serve two requests (long and short) one by one and observe step time and end-to-end time. 
We sample 10 pairs of requests from GovReport dataset~\cite{govreport}, a dataset of long government reports paired with expert-written summaries, and ShareGPT respectively. %
Sampled long and short requests have a median of 13,420 and 426 tokens, respectively.
The long requests require weight offloading to serve while the short requests do not.

\begin{figure}[t]

\begin{center}
\centerline{\includegraphics[width=\columnwidth]{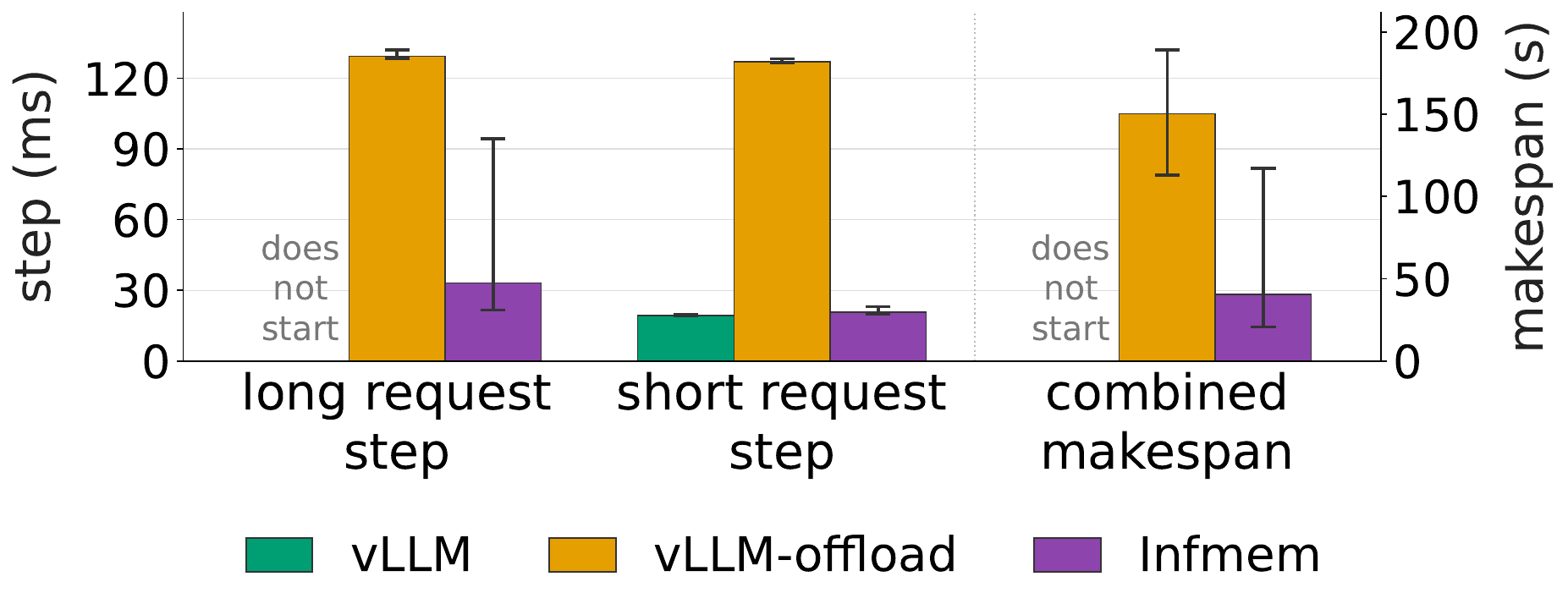}}
{\small \amdnew{(a) NVIDIA RTX 6000 Ada}}\\[1mm]
\centerline{\includegraphics[width=\columnwidth]{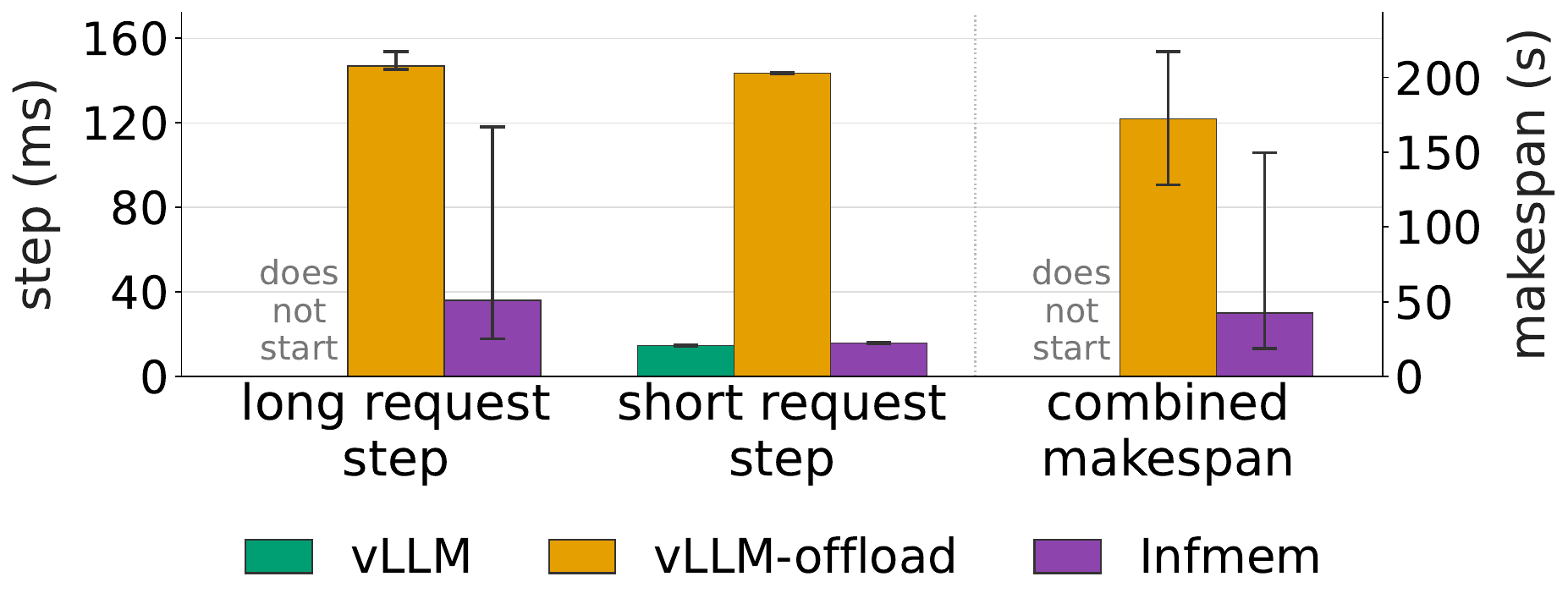}}
{\small \amdnew{(b) AMD Instinct MI210}}
\vspace{-2mm}
\caption{Mean decode step time for long requests, short requests, and combined makespan time to complete the two requests\amdnew{, on the Ada (a) and the MI210 (b)}. Error bars show the maximum and minimum across the ten sampled pairs.}
\vspace{-10mm}
\label{fig:wl2-eval-latency}
\end{center}

\end{figure}

vLLM supports such cases by offloading model weights to make space for \kvcache~(\Cref{sec:motivation:weight-kv}).
However, if the resulting \kvcache is insufficient to store one request's maximum context, then vLLM cannot complete the workload because it cannot adaptively offload additional weights.
Thus, we choose two baselines for vLLM: one that performs no offloading and can only complete the short request (``vLLM'') and the best offloading configuration that can complete all requests (``vLLM-offload'', \amdnew{which offloads the fewest layers that let vLLM hold the longest pair: 7 layers out of 36 on the Ada and 9 on the MI210}).

\paragraph{Results.}
Figure~\ref{fig:wl2-eval-latency} shows that \infmem's mean step time for each request type matches or outperforms that of the best vLLM baseline \amdnew{on both GPUs}.
On long requests, \infmem outperforms vLLM-offload because vLLM-offload must conservatively reserve \kvcache based on the longest request, so a large portion of its \kvcache goes idle. In contrast, \infmem dynamically adjusts resident weight size to every request, resulting in an average \extremelongstepmean \amdnew{(Ada) and \amdlongstepmean (MI210)} lower step time. 

The \emph{maximum} long request step time of \infmem is also \extremelongstepmax \amdnew{(Ada) and \amdlongstepmax (MI210)} shorter than vLLM-offload's because vLLM-offload offloads the same amount for each step, regardless of the current live \kvcache set size, whereas \infmem adaptively offloads more model weights as the \kvcache fills. 
\infmem can then utilize the idle space reserved for prefill activations during decoding and it offloads weights at finer granularity, per weight matrix instead of per layer.

Meanwhile, on short requests, \infmem outperforms vLLM-offload and \amdnew{comes within 2\,ms (Ada) and 1\,ms (MI210) of} the step time of vLLM without offloading.
This shows that \infmem can adaptively disable weight offloading and repurpose \kvcache when it is not needed.
As a result, its end-to-end time is significantly shorter than vLLM-offload's, by \extremeshortstepmean \amdnew{on the Ada and \amdshortstepmean on the MI210}.

\subsection{Case 3: Insufficient memory for all requests' \kvcache}\label{sec:evaluation:wl3}

In this section, we show how \infmem adapts to shifts between prefill-heavy and decode-only steps within a single workload.
The model weights fit comfortably but there are more concurrent requests than \kvcache capacity, making batch size the limiting factor for throughput.

We first use microbenchmarks to show the effectiveness of the retention cap policy (\S\ref{sec:evaluation:wl3:micro}) and the impact of being able to retain a larger batch size. 
Then we evaluate \infmem on an offline inference benchmark under moderate memory pressure.

\paragraph{Setup.}
The synthetic workload uses 32,768-token prompts and each request generates from 1k to 8k tokens.
The end-to-end workload uses GovReport.
The sampled GovReport prompts have a median of 7.9k tokens, a maximum of 21.4k tokens, and generate a median of 680 and a maximum of 1.4k tokens.
All requests arrive at once, so that the \kvcache for all concurrent requests would exceed capacity.

\begin{figure}[t]
    \centering
    \includegraphics[width=\columnwidth]{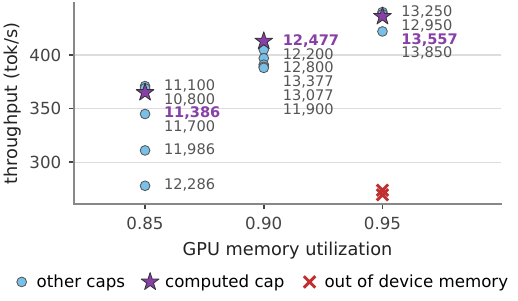}
    \vspace{-5mm}
    \caption{Throughput of \infmem under different retention caps on a synthetic workload with 8k output tokens.}
    \label{fig:wl3-cap}
    \vspace{-3mm}
\end{figure}

\subsubsection{\texorpdfstring{\stnew{Microbenchmarks}}{Microbenchmarks}}\label{sec:evaluation:wl3:micro}

\paragraph{Effectiveness of retention cap.}
The retention cap is a proxy for the point at which the system should preempt an active request from the current batch instead of offloading \kvcache~(\Cref{sec:design:policy:admission}).
Figure~\ref{fig:wl3-cap} sweeps the retention cap on the synthetic workload at three maximum GPU memory utilizations, 0.85, 0.90, and 0.95.
At every point, the retention cap computed at startup comes within a few percent of the best measured cap, without any tuning. %
Too-high caps lose throughput because each step must reload more than the PCIe link can move in that step, while too-low caps lose throughput due to a suboptimal batch size.
At 0.95 GPU memory, two of the larger caps also run out of device memory.

\begin{figure}[t]
    \centering
    \includegraphics[width=0.9\linewidth]{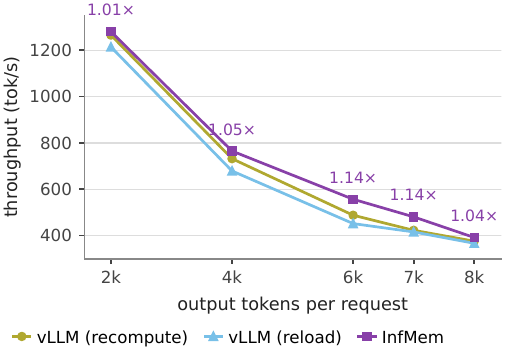}
    \vspace{-4mm}
    \caption{10 requests, 32k-token synthetic prompts. All systems capped at 0.9 GPU memory. vLLM (reload) restores a preempted request's \kvcache from host memory instead of recomputing. Labels are \infmem's throughput relative to vLLM (recompute).}
    \vspace{-3mm}
    \label{fig:wl3-synthetic}
\end{figure}

\paragraph{Throughput vs.~Generation Length.}
Figure~\ref{fig:wl3-synthetic} shows throughput over different output tokens per request, which is a proxy for memory pressure during the decode phase.
At 2k output tokens the \kvcache of five requests fits in vLLM's pool, so \infmem matches vLLM throughput.
As outputs grow, the pool holds five requests' prompts but not their full outputs: at 4k tokens and beyond, vLLM can keep only four long requests running and must preempt the fifth, which must then be later recomputed or reloaded before it can continue.
\infmem keeps the fifth request in the batch and evicts other allocations to host memory to make room, so it can decode five requests per step whereas vLLM decodes four.
As a result, \infmem is 1.05$\times$, 1.14$\times$, \moderatesyntheticmax, and 1.04$\times$ faster at 4k, 6k, 7k, and 8k output tokens.
The gain shrinks at 8k because the amount to offload per step reaches what the link can move in one step.

\subsubsection{\texorpdfstring{\stnew{End-to-End Throughput}}{End-to-End Throughput}}\label{sec:evaluation:wl3:workloads}

\begin{table}[t]
\caption{Throughput on GovReport (40 reports) \amdnew{on both GPUs, at 20.8\,GiB (Ada) and 21.1\,GiB (MI210) of device memory}.}
\label{govreport-table}
\begin{center}
\begin{small}
\begin{sc}
\setlength{\tabcolsep}{4pt}
\setlength{\aboverulesep}{0.3ex}
\setlength{\belowrulesep}{0.3ex}
\renewcommand{\arraystretch}{0.9}
\begin{tabular}{llccc}
\toprule
& & \shortstack{vLLM\\(recomp.)} & \shortstack{vLLM\\(reload)} & InfMem \\
\midrule
\amdnew{Ada}   & Tok/s   & 937          & 918          & \textbf{1269} \\
      & Speedup & 1.00$\times$ & 0.98$\times$ & \textbf{1.35$\times$} \\
\midrule
\amdnew{MI210} & Tok/s   & \amdnew{872}          & \amdnew{847}          & \textbf{\amdnew{1135}} \\
      & Speedup & \amdnew{1.00$\times$} & \amdnew{0.97$\times$} & \textbf{\amdnew{1.30$\times$}} \\
\bottomrule
\end{tabular}
\end{sc}
\end{small}
\end{center}
\vspace{-5mm}
\end{table}

We test on the GovReport dataset.
We give every system a 20.8\,GiB budget, the smallest at which vLLM can fit the longest request.
\amdnew{On the MI210 the same rule gives 21.1\,GiB, because it leaves less memory for the \kvcache at the same budget.}
Table~\ref{govreport-table} shows that \infmem achieves \moderaterealrecompute the throughput of vLLM (recompute) and \moderaterealreload of vLLM (reload) \amdnew{on the Ada, and \amdmoderaterealrecompute and \amdmoderaterealreload on the MI210}.
The reason is that \infmem handles activation memory flexibly.
vLLM permanently reserves 2.2\,GiB for the activation peak of a full prefill batch, even though decode steps need far less.
At small overall budgets, the reserved memory is costly. %
\infmem only needs to reserve the activation memory used by the decode step, temporarily evicting other allocations to make space for prefill steps' activations.
This leaves 4.9\,GiB for the \kvcache, about 1.5$\times$ as much as for vLLM \amdnew{(5.5\,GiB and 1.7$\times$ on the MI210)}.
\infmem can therefore admit more requests into the batch from the start and if decoding exceeds capacity, evicts allocations to host memory instead of preempting an entire request.

\begin{figure*}[t]
  \centering
  \includegraphics[width=0.9\textwidth]{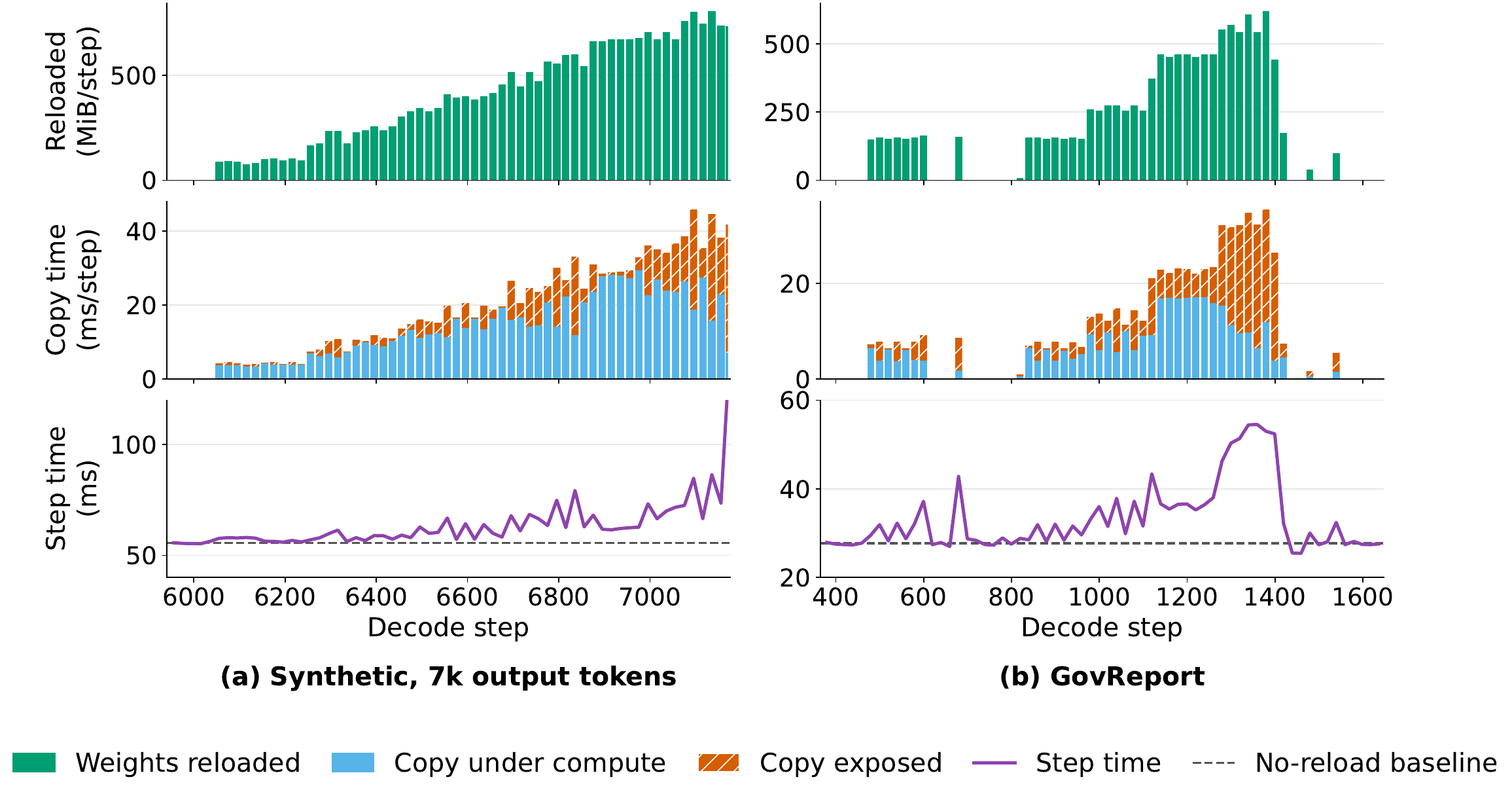}
  \vspace{-2mm}
  \caption{\infmem's weight reloads in the first overflow region of (a) the synthetic workload with 7k output tokens and (b) GovReport, whose first region spans two overflow episodes. Each bar is the mean over 20 consecutive decode steps. Top: weights reloaded per step. Middle: copy time per step, split into the part hidden under compute and the part the step waits for. Bottom: step time, against the step time of comparable steps without reloads (dashed). The last bin in (a) covers only 6 steps.}
  \vspace{-2mm}
  \label{fig:wl3-reload-episode}
\end{figure*}
\subsubsection{Cost of overflow steps.}
Figure~\ref{fig:wl3-reload-episode} breaks down the steps in the first overflow region of each run. Overflow is confined to 16\% (synthetic) and 20\% (GovReport) of decode steps and costs 2.9\% and 4.6\% of total decode time.
\infmem prefetches evicted weights only within the CPU--GPU execution gap: a reload is issued when the host reaches the piece that needs it, so only the GPU work already queued ahead of that piece can hide the copy, and this window is not always enough.
Early in an overflow region, little is evicted per step (about 150\,MiB), the evicted weights belong to late pieces, and 85\% (synthetic) and 70\% (GovReport) of the copy time is hidden under compute; a step is only 2--3\,ms slower than a comparable step without reloads.
As the \kvcache grows, more weights must be evicted per step (690 and 500\,MiB by the end of the region), and the evictions reach earlier pieces, which have little compute queued ahead of them. Only 70\% and 43\% of the copy is then hidden, and a step is 15 and 18\,ms slower. GovReport suffers more because its steps carry half as much compute (28 vs.\ 56\,ms) to hide copies behind.

\section{Related Works}
\label{sec:related_works}

\paragraph{Offloading for LLM inference.} FlexGen~\cite{sheng2023flexgen} also places weights, KV cache, and activations across GPU, CPU, and disk, choosing the placement by solving a cost model for a given model, hardware, and workload. However, it targets offline batch inference with fixed sequence lengths, so its policy is computed once and stays fixed for the whole run. DeepSpeed ZeRO-Inference~\cite{aminabadi2022deepspeed}, HF Accelerate, and vLLM's weight offloading are similarly static, exposing the number of offloaded layers as a user knob, while NEO~\cite{jiang2025neo} offloads part of the attention computation and its KV cache to the host CPU. In contrast, Infmem decides residency for every tensor at run time under a single memory budget, adapting to dynamic workloads.

Another line of work offloads the \kvcache{} below the GPU: vLLM's native
offloading connector, \kvcache{} stores such as LMCache~\cite{cheng2025lmcache}
and Mooncake~\cite{mooncake}, and session-level policies such as
CachedAttention~\cite{gao2024costefficientlargelanguagemodel}. All of them
manage only the \kvcache{}, and all take the GPU-resident \kvcache{} size as
the engine fixed it at startup.

\paragraph{Elastic KV cache management.} vTensor~\cite{xu2024vtensor} and vAttention~\cite{prabhu2025vattention} use CUDA virtual memory management to back a contiguous virtual KV cache range with physical chunks on demand, and kvcached~\cite{yu2026prism} applies a similar idea to share GPU memory across models. Infmem builds on the same mechanism, but unlike these KV-only systems, it lets weights, KV cache, and activations share one budget and pages KV chunks of running requests to host memory instead of preempting them. eLLM~\cite{xu2026ellmelasticmemorymanagement} elastically manages activations and \kvcache, but it excludes model weights from its memory view and thus lacks a unified view of all memory consumers.

\section{Conclusion}
\label{sec:conclusion}
There are inherent tradeoffs in memory allocation across model weights, \kvcache, and activations in inference systems. We demonstrated that the static memory distribution used in current serving engines is therefore suboptimal for shifting workloads. To solve this, we proposed a unified and adaptive memory manager and offloader \infmem. \infmem achieves a global view of all engine memory and intercepts tensor and \kvcache management. With online and generic eviction policies, \infmem is able to achieve up to \extremeshortstepmean faster step time compared with vLLM baseline.

\bibliography{example_paper}
\bibliographystyle{preprint}

\end{document}